\documentclass[a4paper,notitlepage,12pt]{article}
\usepackage[tbtags]{amsmath}
\usepackage{amsfonts}
\usepackage{amsthm}
\usepackage{needspace}
\usepackage{amsmath}
\usepackage{color}

\usepackage{graphicx,amssymb}
\usepackage{multirow}
\usepackage{rotating}
\usepackage{mathrsfs}
\usepackage{epstopdf}
\usepackage{enumerate}
\usepackage{pdflscape}
\usepackage{geometry}
\usepackage{natbib}
\usepackage{changepage}
\usepackage{dcolumn}
\usepackage{tabularx}
\usepackage{subfig}
\usepackage{mathabx}
\usepackage[mathscr]{euscript}
\usepackage{diagbox}

\usepackage{xr-hyper}

\usepackage{booktabs}
\usepackage{floatrow}
\usepackage{tikz}
\usetikzlibrary{graphs}
\usepackage{mathdots}
\usepackage{algorithm}
\usepackage{algorithmicx}
\usepackage{algpseudocode}
\newcolumntype{d}[1]{D{.}{.}{#1}}
\newcolumntype{Y}{>{\raggedleft\arraybackslash}X}
\newcolumntype{Z}{>{\centering\arraybackslash}X}

\newtheoremstyle{reorderedresults}
{\topsep}{\topsep}{\itshape}{}
{\bfseries}{.}{5pt plus 1pt minus 1pt}{}
\theoremstyle{reorderedresults}

\theoremstyle{plain}
\newtheorem{assum}{Assumption}
\theoremstyle{reorderedresults}
\newtheorem{thm}{Theorem}
\theoremstyle{plain}
\theoremstyle{remark}
\newtheorem{remark}{Remark}

\DeclareMathOperator*{\argmin}{argmin}

\DeclareMathOperator*{\diag}{diag}
\DeclareMathOperator*{\cov}{cov}
\DeclareMathOperator*{\var}{var}
\newcommand{\bm}[1]{\mbox{\boldmath{$#1$}}}
\renewcommand{\baselinestretch}{1.685}
\numberwithin{equation}{section}
\newcommand{\cm}[1]{\mbox{\boldmath$\mathscr{#1}$}}
\usepackage[hidelinks]{hyperref}
\newcommand{\rank}{\mathrm{rank}}
\newcommand{\vect}{\mathrm{vec}}
\newcommand{\vech}{\mathrm{vech}}
\newcommand{\cmt}[1]{\mbox{\boldmath\scriptsize$\mathscr{#1}$}}
\newcommand{\Fr}{{\mathrm{F}}}
\newcommand{\op}{{\mathrm{op}}}
\newcommand{\sumT}{\sum_{t=1}^T}
\newcommand{\ssumT}{\frac{1}{T}\sum_{t=1}^T}
\newcommand{\sumP}{\sum_{j=1}^P}
\newcommand{\y}{\bm{y}}
\newcommand{\x}{\bm{x}}

\newcommand{\A}{\bm{A}}

\newcommand{\U}{\bm{U}}
\newcommand{\V}{\bm{V}}
\newcommand{\Y}{\bm{Y}}

\newcommand{\e}{\bm{e}}
\newcommand{\D}{\bm{\Delta}}

\newcommand{\E}{\mathbb{E}}

\newcommand{\hf}{\mathrm{hf}}

\usepackage{xcolor}
\definecolor{supplementlinkblue}{RGB}{64,139,190}
\hypersetup{colorlinks=true, linkcolor=blue, citecolor=blue,
            filecolor=supplementlinkblue}

\begingroup

\endgroup
\begin{document}

	\title{\vspace{-15mm} High-dimensional autoregressive time series modeling for realized volatility matrices}
	\author{Huiling Yuan, Kexin Lu, Lan Li and Guodong Li\footnote{Address for correspondence: Guodong Li, Department of Statistics and Actuarial Science, University
			of Hong Kong, Hong Kong, China. Email: gdli@hku.hk}
				\\ \textit{Donghua University and University of Hong Kong}}
		\maketitle
\vspace{-10mm}
\begin{abstract}
Symmetric matrix-valued time series play an important role in economics and finance, where forecasts of realized volatility matrices inform portfolio allocation and risk management. This paper proposes a symmetric matrix autoregressive model with symmetry-preserving bilinear forms, and a low Tucker rank constraint is imposed to the tensor formed by coefficient matrices. The resulting model yields shared low-dimensional response and predictor spaces, and hence a low-dimensional representation of variation across lags. For directly observed matrices, non-asymptotic estimation error bounds are established for the coefficient matrices under the corresponding restricted design conditions. When realized volatility matrices estimated from high-frequency data are used as proxies for latent integrated volatility matrices, the bounds are extended to account for both volatility-estimation and sample-centering errors under a conditional concentration assumption. Simulation experiments evaluate the finite-sample performance of the proposed methodology, and a rolling-window evaluation using data on 200 constituents of the Standard \& Poor's 500 index shows that the method achieves lower one-step-ahead mean squared prediction errors than each of the three benchmarks.
\end{abstract}
	
\textit{Keywords:} High-dimensional time series, High-frequency data, Realized volatility matrices, Symmetric matrix autoregression, Tucker decomposition. 

\newpage
\section{Introduction}
\label{section1}

Daily integrated volatility matrices measure the cumulative variation
and covariation of asset log prices over a trading day. These matrices
are latent under discrete sampling, and realized covariance (RCOV)
matrices constructed from high-frequency intraday returns provide
observable estimates of them \citep{B:2004,Anderson:2003}. 
It plays an important role to forecast covariances of
daily asset returns in portfolio
allocation and risk management
\citep{BollersandPattonandQuaedvlieg:2018,opschoor2018new}.
For $N$ assets, each matrix has $q=N(N+1)/2$ distinct entries, so an
unrestricted vector autoregression for the half-vectorized series
requires $q^2$ coefficients per lag, more than $4\times 10^8$ when
$N=200$. Moreover, when high-frequency estimates are used as proxies for the
latent integrated volatility matrices, their estimation errors enter
both the response and predictors. These considerations motivate a parsimonious autoregressive framework
that exploits matrix symmetry, along with an analysis of how these
errors affect the estimation of autoregressive coefficients and the prediction of future RCOVs.

A common approach to modeling RCOV dynamics is to half-vectorize
the RCOV matrix \citep{callot2017modeling} or its logarithmic
transformation \citep{bauer2011forecasting}.
\citet{chiriac2011modelling} applied the Cholesky decomposition to
RCOV matrices and modeled the vectorized Cholesky factors using a
long-memory process.
These approaches specify the dynamics in vector coordinates, which
can make the matrix-level dynamics harder to interpret.
At the matrix level, \citet{gourieroux2009wishart} proposed a Wishart
autoregressive process for volatility matrices.
\citet{golosnoy2012conditional} developed a conditional autoregressive
Wishart model with an autoregressive moving average structure for
the scale matrix.
Subsequent models allow for more flexible location and scale structures
\citep{yu2017generalized} and more general error distributions
\citep{zhou2022time}.
See also \citet{opschoor2018new} for other approaches to modeling RCOV
matrices directly.
Several of the matrix-valued autoregressive models discussed above
use bilinear lag terms of the form found in the BEKK-GARCH
specification \citep{Engle:1995}, and these terms also motivate
our model design.
Related bilinear forms arise in covariance regression,
where the covariance matrix is latent \citep{Zou:2017}.
Building on these developments, we impose low-rank structure on
the lag coefficient matrices to obtain a parsimonious autoregression
with a supervised factor interpretation.

Low-rank restrictions on autoregressive coefficients have also been
studied for more general matrix- and tensor-valued time series.
\citet{WangZhang2025} study low-rank coefficient structure in the
matrix autoregression of \citet{chen2021}, with related work by
\citet{Xiao2022}. \citet{lihan2021} extend matrix autoregression to
tensor-valued time series, and \citet{wang2024} impose low Tucker rank
on the transition tensor. A related line of research develops
unsupervised factor models for matrix-valued time series
\citep{chen2020constrained,Chenfan2023,Chang2023} and tensor-valued
time series \citep{Chenyangzhang2022,Hanzhang2023,Han2024b}.
In an autoregressive model, low-rank coefficients can also yield
a supervised factor interpretation \citep{Huang2025,WangZhang2025}.
The response space contains the predictable component of the current
observation, and the conditional mean depends on lagged observations
through their projections onto the predictor space. For symmetric
matrix-valued time series, the question is how to obtain such
low-dimensional response and predictor spaces through bilinear
lag terms that preserve symmetry.

This paper develops a modeling and estimation framework for
high-dimensional symmetric matrix-valued time series, including
RCOV series, based on a novel low-rank symmetric matrix autoregressive
(LR-SMAR) model. The model specifies the dynamics directly in matrix
form through bilinear lag terms $\bm{A}_j \bm{Y}_{t-j} \bm{A}_j^{\prime}$,
which preserve symmetry \citep{gourieroux2009wishart}.
Moreover, we impose a low Tucker rank on the tensor formed by
the lag coefficient matrices $\bm{A}_1,\ldots,\bm{A}_P$.
The resulting model has low-dimensional response and predictor
spaces shared across lags, yielding a supervised factor interpretation.
Our three main contributions are as follows.

\begin{itemize}
	\item The proposed LR-SMAR model uses low-rank
	structure to describe how the coefficients vary across lags.
	Specifically, a low
	Tucker rank is imposed to the tensor formed by the coefficient matrices $\A_j$ in the
	bilinear lag terms, giving these matrices a common low-dimensional
	basis across lags. The response and predictor factors are obtained
	by projecting the observed matrices onto their respective
	low-dimensional spaces. See Section~\ref{section2} for details.
	
	\item In Section~\ref{section3}, we establish non-asymptotic estimation error bounds under separate
	restricted design conditions, which can hold even when the predictor
	covariance matrix is singular. The local bound applies to rank-constrained
	candidates in a neighborhood of the true coefficient tensor that attain
	no greater least-squares loss than the true tensor. The global bound
	applies to every constrained least-squares minimizer over a bounded
	parameter domain. The analysis allows structured innovations with
	sub-exponential tails.
	
	\item The proposed LR-SMAR methodology is applied in
	Section~\ref{section4} to daily integrated volatility matrices
	using estimates constructed from high-frequency data. We obtain
	a conditional local error bound and a global non-asymptotic error
	bound that account for errors from high-frequency volatility
	estimation and sample centering, in addition to autoregressive
	estimation error. Both bounds rely on a conditional concentration
	assumption to control interactions between the daily innovations
	and the volatility-estimation errors.
\end{itemize}

For a large number of assets, integrated volatility matrices are
often modeled as the sum of a low-rank component and a sparse
component \citep{Ait2017,Fan2016}. The principal orthogonal complement
thresholding (POET) procedure exploits this structure to regularize
daily volatility estimates \citep{KimFan2018}. \citet{KimFan} model the
dynamics of the eigenvalues of the low-rank component, with related
work by \citet{Shin2023}. In our application, we estimate the LR-SMAR
model using daily volatility matrices obtained by POET. The model
captures the dynamics of the daily volatility matrix through shared
low-dimensional structure in the autoregressive coefficients.
Our estimation error bounds account for the discrepancy between
the latent integrated volatility matrices and their POET estimates.

In addition, Section~\ref{section5} reports simulation results on the finite-sample
performance of the proposed method. Section~\ref{section6} presents an
empirical analysis of high-frequency data for S\&P 500 constituent stocks.
Section~\ref{section7} concludes the paper with a brief discussion.
The supplementary material contains all technical proofs.

Throughout the paper, calligraphic capital letters such as
$\cm{A}$ and $\cm{B}$ denote tensors. See the supplementary material
for a brief introduction to tensor notation and Tucker decomposition.
For two scalars $a$ and $b$, let $a\wedge b=\min\{a,b\}$ and
$a\vee b=\max\{a,b\}$.
For vectors $\boldsymbol{a}$ and $\boldsymbol{b}$, we write
$\langle\boldsymbol{a},\boldsymbol{b}\rangle=\sum_j a_j b_j$
for their inner product and
$\|\boldsymbol{a}\|_2=\sqrt{\langle\boldsymbol{a},\boldsymbol{a}\rangle}$
for the $\ell_2$-norm of $\boldsymbol{a}$.
For a matrix $\boldsymbol{A}\in\mathbb{R}^{d_1\times d_2}$, let
$\boldsymbol{A}^{\prime}$, $\operatorname{rank}(\boldsymbol{A})$, and
$\sigma_{\max}(\boldsymbol{A})$ denote its transpose, rank, and
largest singular value, respectively. For a nonzero matrix
$\boldsymbol{A}$, let $\sigma_{\min}(\boldsymbol{A})$ denote its
smallest nonzero singular value. The operator and Frobenius norms
are defined as $\|\boldsymbol{A}\|_{\mathrm{op}}
=\sigma_{\max}(\boldsymbol{A})$ and
$\|\boldsymbol{A}\|_{\mathrm{F}}=(\sum_{i,j}A_{ij}^2)^{1/2}$,
respectively. For a real symmetric matrix, $\lambda_{\max}$ and
$\lambda_{\min}$ denote its largest and smallest eigenvalues,
respectively. For $d_1\geq d_2$, let
$\mathcal{O}^{d_1\times d_2}
=\{\boldsymbol{A}\in\mathbb{R}^{d_1\times d_2}:
\boldsymbol{A}^{\prime} \boldsymbol{A}=\boldsymbol{I}_{d_2}\}$ denote the set
of matrices with orthonormal columns, where $\boldsymbol{I}_{d_2}$
is the identity matrix of order $d_2$.
Finally, for any two sequences $x_n$ and $y_n$, we denote
$x_n \lesssim y_n$ if there exists an absolute constant $C>0$ such that
$x_n \leqslant C y_n$, and $x_n \gtrsim y_n$ if $x_n \geqslant C y_n$.

\section{Autoregressive models for symmetric matrices}
\label{section2}

Let $\{\Y_t\}$ be a time series of symmetric matrices with
$\Y_t\in\mathbb{R}^{N\times N}$ and $\Y_t=\Y_t^{\prime}$.
We specify its dynamics through an autoregression with bilinear lag
terms \citep{gourieroux2009wishart,WangZhang2025},
\begin{equation}
	\label{eq:bilinear_arp}
	\Y_t = \sumP \A_j\Y_{t-j}\A_j^{\prime} + \bm{E}_t,
\end{equation}
where $P$ is the autoregressive order, and
$\A_j\in\mathbb{R}^{N\times N}$ with $j=1,\ldots,P$ are the coefficient matrices. The innovations $\{\bm{E}_t\}$ are i.i.d.\
symmetric matrices satisfying $\E(\bm{E}_t)=\bm{0}$ and
$\E\|\bm{E}_t\|_{\mathrm{F}}^2<\infty$.
We refer to \eqref{eq:bilinear_arp} as the symmetric matrix
autoregressive (SMAR) model.

Note that
$\vect(\Y_t)=\sum_{j=1}^P(\A_j\otimes\A_j)\vect(\Y_{t-j})
+\vect(\bm{E}_t)$,
where $\vect(\cdot)$ stacks the columns of a matrix into a vector.
Since $\Y_t$ and $\bm{E}_t$ are symmetric, their distinct entries
can be collected in $\y_t=\vech(\Y_t)\in\mathbb{R}^q$ and
$\e_t=\vech(\bm{E}_t)\in\mathbb{R}^q$, where $q=N(N+1)/2$ and
$\vech(\cdot)$ stacks the lower-triangular entries columnwise.
Then model \eqref{eq:bilinear_arp} admits the half-vectorized representation
\begin{equation}
	\label{eq:bilinear_arp_vech}
	\y_t=\sum_{j=1}^P f(\A_j\otimes\A_j)\y_{t-j}+\e_t,
\end{equation}
where $f$ is defined using the elimination matrix
$\bm{L}_N\in\mathbb{R}^{q\times N^2}$ and the duplication matrix
$\bm{D}_N\in\mathbb{R}^{N^2\times q}$.
For any symmetric matrix $\bm{X}\in\mathbb{R}^{N\times N}$,
these matrices satisfy $\vech(\bm{X})=\bm{L}_N\vect(\bm{X})$ and
$\vect(\bm{X})=\bm{D}_N\vech(\bm{X})$.
Specifically, $\bm{L}_N$ selects the lower-triangular entries,
while $\bm{D}_N$ reconstructs the full vectorization by duplicating
the off-diagonal entries.
Let $f(\bm{M})=\bm{L}_N\bm{M}\bm{D}_N$, where
$\bm{M}\in\mathbb{R}^{N^2\times N^2}$.
The identity
$\vect(\A_j\bm{X}\A_j^{\prime})
=(\A_j\otimes\A_j)\vect(\bm{X})$ then gives
\begin{align*}
	f(\A_j\otimes\A_j)\vech(\bm{X})
	=\bm{L}_N(\A_j\otimes\A_j)\bm{D}_N\vech(\bm{X})=\vech(\A_j\bm{X}\A_j^{\prime}).
\end{align*}
Thus, $f(\A_j\otimes\A_j)$ gives the half-vectorized representation
of the transformation that premultiplies a symmetric matrix $\bm{X}$
by $\A_j$ and postmultiplies it by $\A_j^{\prime}$.

For a coefficient tensor $\cm{A}$ with frontal slices
$\A_1,\ldots,\A_P$, collect the lag-specific coefficient operators
in the block transition matrix
\begin{equation}
	\label{eq:theorem1-transition}
	\bm{B}(\cm{A})
	= \bigl(
	\bm{L}_N(\A_1\otimes\A_1)\bm{D}_N,\ldots,
	\bm{L}_N(\A_P\otimes\A_P)\bm{D}_N
	\bigr)
	\in \mathbb{R}^{q\times qP}.
\end{equation}
For the true coefficient tensor $\cm{A}^*$, write
$\bm{B}^*=\bm{B}(\cm{A}^*)$.
Let $\x_t=(\y_{t-1}^{\prime},\ldots,\y_{t-P}^{\prime})^{\prime}$.
Then \eqref{eq:bilinear_arp_vech} becomes
$\y_t=\bm{B}(\cm{A})\x_t+\e_t$.
The associated matrix polynomial is
$\cm{A}(z)=\bm{I}_q-\sum_{j=1}^P f(\A_j\otimes\A_j)z^j$,
where $z\in\mathbb{C}$.
We impose the following stationarity conditions.
\begin{assum}
	\label{assum:stationary}
	The matrix polynomial $\cm{A}(z)$ satisfies
	$\det\{\cm{A}(z)\}\neq 0$ for every $z\in\mathbb{C}$ with $|z|\leq 1$.
	The observed series follows the causal stationary solution of
	\eqref{eq:bilinear_arp_vech}.
\end{assum}

The coefficient matrices of model \eqref{eq:bilinear_arp} can be rearranged into a tensor \(\cm{A} \in \mathbb{R}^{N \times N \times P}\) such that its mode-1 unfolding is  \(\cm{A}_{(1)} = (\A_1, \A_2, \cdots, \A_P)\).
Suppose that the coefficient tensor $\cm{A}$ has multilinear rank $(r_1,r_2,r_3)$, i.e., $\rank(\cm{A}_{(j)}) = r_j$ for $1\leq j \leq 3$. As a result, there exists a Tucker decomposition \citep{Tucker:1966, DeLathauwer2000},
\begin{equation}
		\label{tensor-2}
		\cm{A} = \cm{G} \times_1 \U \times_2 \bm{V} \times_3 \bm{L},
\end{equation}
where \(\cm{G} \in \mathbb{R}^{r_1 \times r_2 \times r_3}\) is the core tensor, and \(\U \in \mathbb{R}^{N \times r_1}\), \(\bm{V} \in \mathbb{R}^{N \times r_2}\) and \(\bm{L} \in \mathbb{R}^{P \times r_3}\) are factor matrices. We call model \eqref{eq:bilinear_arp}, together with the low-rank constraint at \eqref{tensor-2}, the low-rank symmetric matrix autoregressive (LR-SMAR) model for simplicity.

\begin{remark}[Identification up to lag-specific signs]
	\label{remark:sign-identification}
	Replacing $\A_j$ by $-\A_j$ at any lag leaves the conditional mean
	unchanged. We therefore evaluate coefficient estimation error up to
	lag-specific signs. See Lemma~C.1 in the
	supplementary material for identification conditions.
\end{remark}
	
\begin{remark}
	\label{remark1}
	The Tucker decomposition in \eqref{tensor-2} is nonunique, since
	$\cm{A}=\cm{G}\times_1\U\times_2\V\times_3\bm{L}
	=\left(\cm{G}\times_1\bm{O}_1\times_2\bm{O}_2\times_3\bm{O}_3\right)
	\times_1\left(\U\bm{O}_1^{-1}\right)
	\times_2\left(\V\bm{O}_2^{-1}\right)
	\times_3\left(\bm{L}\bm{O}_3^{-1}\right)$
	for any invertible matrices $\bm{O}_i\in\mathbb{R}^{r_i\times r_i}$,
	$i=1,2,3$.
	In the higher-order singular value decomposition (HOSVD), the columns
	of $\U$, $\V$, and $\bm{L}$ are chosen as the leading $r_1$, $r_2$,
	and $r_3$ left singular vectors of $\cm{A}_{(1)}$, $\cm{A}_{(2)}$,
	and $\cm{A}_{(3)}$, respectively. The core tensor is then given by
	$\cm{G}=\cm{A}\times_1\U^{\prime}\times_2\V^{\prime}
	\times_3\bm{L}^{\prime}$. The factor matrices have orthonormal
	columns, and the core tensor is all-orthogonal, meaning that the
	rows of $\cm{G}_{(j)}$ are pairwise orthogonal for $j=1,2,3$.
\end{remark}

The Tucker basis ambiguity concerns different decompositions of the
same coefficient tensor. The lag-specific sign ambiguity in
Remark~\ref{remark:sign-identification} persists even with orthonormal
Tucker factors. Flipping the sign of the $j$th row of $\bm{L}$
changes $\A_j$ to $-\A_j$ and preserves the orthonormality of the
columns of $\bm{L}$.

By Remark~\ref{remark1}, we may choose the three factor matrices
in \eqref{tensor-2} to have orthonormal columns without loss of
generality, so that $\U\in\mathcal{O}^{N\times r_1}$,
$\bm{V}\in\mathcal{O}^{N\times r_2}$, and
$\bm{L}\in\mathcal{O}^{P\times r_3}$.
Let $\cm{S}=\cm{G}\times_3\bm{L}\in\mathbb{R}^{r_1\times r_2\times P}$
and denote its $j$th frontal slice by
$\bm{S}_j\in\mathbb{R}^{r_1\times r_2}$ for $1\leq j\leq P$.
Then $\cm{S}_{(1)}=(\bm{S}_1,\ldots,\bm{S}_P)$ and
$\cm{A}=\cm{S}\times_1\U\times_2\bm{V}$, so that
$\A_j=\U\bm{S}_j\bm{V}^{\prime}$ with $1\leq j\leq P$.
The LR-SMAR model in \eqref{eq:bilinear_arp} and \eqref{tensor-2}
can therefore be rewritten as
\begin{equation}
	\label{eq:bilinear_arp_lowrank}
	\Y_t = \sumP \U\bm{S}_j\bm{V}^{\prime}\Y_{t-j}
	\bm{V}\bm{S}_j^{\prime}\U^{\prime}+\bm{E}_t,
	\quad\text{and hence}\quad
	\U^{\prime}\Y_t\U = \sumP \bm{S}_j\bm{V}^{\prime}\Y_{t-j}
	\bm{V}\bm{S}_j^{\prime}+\U^{\prime}\bm{E}_t\U.
\end{equation}
The columns of $\U$ and $\bm{V}$ form orthonormal bases for the
response and predictor spaces, respectively.
Under the assumed multilinear ranks,
$\mathcal{M}(\U)=\operatorname{col}(\cm{A}_{(1)})$ and
$\mathcal{M}(\bm{V})=\operatorname{col}(\cm{A}_{(2)})$.
These spaces and their orthogonal projection matrices
$\bm{P}_1=\U\U^{\prime}$ and $\bm{P}_2=\bm{V}\bm{V}^{\prime}$
are uniquely determined by $\cm{A}$ and are invariant under
lag-specific sign changes.
In model \eqref{eq:bilinear_arp_lowrank}, the projected matrices
$\U^{\prime}\Y_t\U\in\mathbb{R}^{r_1\times r_1}$ and
$\bm{V}^{\prime}\Y_{t-j}\bm{V}\in\mathbb{R}^{r_2\times r_2}$
serve as the response and predictor factors, respectively, giving
the LR-SMAR model a supervised factor interpretation
\citep{Bai2016,Huang2025}.

Specifically, let $\U^\perp\in \mathcal{O}^{N \times (N-r_1)}$ such that $(\U,\U^\perp)$ is an $N\times N$ orthonormal matrix, and then $\bm{P}_1^\perp = \U^\perp{\U^{\perp}}^{\prime}$ is the projection matrix of $\mathcal{M}(\U^\perp)$, i.e., orthogonal complement of subspace \(\mathcal{M}(\U)\).
We first project the response $\Y_t$ onto $\mathcal{M}(\U)$ and $\mathcal{M}(\U^\perp)$, i.e., $\Y_t=\bm{P}_1 \bm{Y}_t {\bm{P}_1} + \bm{P}_1 \bm{Y}_t {\bm{P}_1^\perp}+ 	\bm{P}_1^\perp \bm{Y}_t {\bm{P}_1} + \bm{P}_1^\perp \bm{Y}_t {\bm{P}_1^\perp}$, and it can be verified that
	\begin{equation*}
		\bm{P}_1 \bm{Y}_t {\bm{P}_1^\perp}= \bm{P}_1 \bm{E}_t {\bm{P}_1^\perp}, \hspace{3mm}	\bm{P}_1^\perp \bm{Y}_t {\bm{P}_1}=\bm{P}_1^\perp \bm{E}_t {\bm{P}_1}, \hspace{3mm} \bm{P}_1^\perp \bm{Y}_t {\bm{P}_1^\perp}=\bm{P}_1^\perp \bm{E}_t {\bm{P}_1^\perp},
	\end{equation*}
	and $\bm{P}_1 \bm{Y}_t {\bm{P}_1}=\sumP \U \bm{S}_j\bm{V}^{\prime} \Y_{t-j} \bm{V}\bm{S}_j^{\prime} \U^{\prime}+ \bm{P}_1 \bm{E}_t {\bm{P}_1}$.
	As a result, {the component of $\Y_t$ predictable from the past}
	is contained in $\mathcal{M}(\U)$, whereas the remaining
	components are purely idiosyncratic and serially independent.
	In fact, from \eqref{eq:bilinear_arp_lowrank}, we obtain a static factor representation
	\begin{equation}\label{eq:factor}
	\Y_t = \U\bm{F}_t\U^{\prime} + \bm{E}_t
	\hspace{5mm}\text{with}\hspace{5mm}
	\bm{F}_t = \sumP \bm{S}_j\bm{V}^{\prime} \Y_{t-j} \bm{V}\bm{S}_j^{\prime},
	\end{equation}
	and the corresponding {loading} space is exactly $\mathcal{M}(\U)$.

	To reduce the predictor dimension, we project $\Y_{t-j}$ onto $\mathcal{M}(\bm{V})$, leading to $\bm{P}_2\Y_{t-j}\bm{P}_2^{\prime}$.
	For random matrices $\bm{X}_1,\bm{X}_2$, and $\bm{Z}$, the partial covariance function is usually used to measure the relationship between $\bm{X}_1$ and $\bm{X}_2$ after removing the effects of $\bm{Z}$, and it is defined as
	$\mathrm{pcov}(\bm{X}_1,\bm{X}_2\vert \bm{Z}) = \mathrm{cov}(\bm{X}_1-\mathbb{E}[\bm{X}_1|\bm{Z}],\bm{X}_2-\mathbb{E}[\bm{X}_2|\bm{Z}])$, where
	$\mathbb{E}[\bm{X}_i|\bm{Z}]$ is the conditional expectation.
{With Assumption \ref{assum:stationary}
		and the innovation conditions stated above, it follows that}
	\begin{align*}
		\mathrm{pcov}(\Y_t,\Y_{t-l}\vert \bm{P}_2\Y_{t-j}\bm{P}_2',1\leq j\leq P) = 0 \hspace{3mm}\text{for all $l\geq 1$}.
	\end{align*}
	Thus, the projected predictors $\bm{V}'\Y_{t-j}\bm{V}$ retain all lagged information used by the conditional mean of $\Y_t$.
	We therefore refer to \eqref{eq:bilinear_arp_lowrank} as a supervised factor model to emphasize its response and predictor interpretation \citep{Huang2025}.

Finally, define $\cm{H}=\cm{G}\times_1\U\times_2\bm{V}
\in\mathbb{R}^{N\times N\times r_3}$, and let $\bm{H}_k$
denote its $k$th frontal slice. Then
$\cm{H}_{(1)}=(\bm{H}_1,\ldots,\bm{H}_{r_3})$ and
$\cm{A}=\cm{H}\times_3\bm{L}$.
Accordingly, the coefficient matrices $\bm{A}_j$ can be represented as $\bm{A}_j = \sum_{k=1}^{r_3} \bm{L}_{j,k} \bm{H}_k$, where $\bm{L}_{j,k}$ is the $(j,k)$-th entry of $\bm{L}$.
Together with $\rank(\cm{A}_{(3)})=r_3$, this representation
implies that $\bm{H}_1,\ldots,\bm{H}_{r_3}$ form a basis for
$\operatorname{span}\{\A_1,\ldots,\A_P\}$.
Lag-specific sign changes leave this coefficient span unchanged
and map the lag space
$\mathcal{M}(\bm{L})=\operatorname{col}(\cm{A}_{(3)})$
to $\mathcal{M}(\bm{D}_s\bm{L})$, where
$\bm{D}_s=\operatorname{diag}(s_1,\ldots,s_P)$ with
$s_j\in\{-1,1\}$.

Under the global restricted design condition \eqref{eq:global-design}
in Section~\ref{section3.1}, the coefficient span is identifiable
within $\bm{\Theta}$, and the lag space is identifiable up to these
sign transformations. See Lemma~C.1(ii)
in the supplementary material. The restricted design condition
accommodates singular predictor covariance matrices, as discussed
in Remark~\ref{remark:gamma-singular}.
The individual basis matrices $\bm{H}_k$ and the columns of
$\bm{L}$ depend on the choice of Tucker bases.
The lag structure is learned from the data, whereas a standard HAR
model uses fixed daily, weekly, and monthly averages.

	\section{High-dimensional estimation}
	\label{section3}
	\subsection{Ordinary least squares estimation}
	\label{section3.1}
	
	Consider an observed matrix-valued time series $\{\Y_{-P+1},\ldots,\Y_0,\Y_1,\ldots,\Y_T\}$, generated by model \eqref{eq:bilinear_arp}, with the low-rank constraint at \eqref{tensor-2}. We denote the true coefficient matrices by $\A_j^*$ and the corresponding coefficient tensor by $\cm{A}^*$.
For given Tucker rank bounds $(r_1,r_2,r_3)$, let
$\bar\delta_A>0$ be a fixed finite upper bound satisfying
$\max_{1\leq j\leq P}\|\A_j^*\|_{\Fr}\leq\bar\delta_A$.
The corresponding parameter space can be defined as
\begin{align}
\bm\Theta(r_1,r_2,r_3,\bar\delta_A)
=\left\{\cm A\in\mathbb R^{N\times N\times P}:
\rank(\cm A_{(i)})\leq r_i,\ i=1,2,3,\ 
\max_{1\leq j\leq P}\|\A_j\|_{\Fr}\leq\bar\delta_A\right\}.
\label{parameter_space}
\end{align}
For brevity, we write $\bm\Theta=\bm\Theta(r_1,r_2,r_3,\bar\delta_A)$
and assume that $\cm A^*\in\bm\Theta$.

This paper {considers} ordinary least squares (OLS) estimation. A possible loss function based on \eqref{eq:bilinear_arp} is $\cm{L}_T(\cm{A}) = T^{-1}\sumT\|\Y_t - \sum_{j=1}^P \A_j \Y_{t-j} \A_j'\|_\Fr^2$, which computes the mean squared error over the entire matrix. Because the observations are symmetric, this loss counts each off-diagonal squared error twice and each diagonal squared error once.
To weight each distinct matrix entry equally, we use the lower-triangular entries as in \eqref{eq:bilinear_arp_vech}.  Specifically, let $\bm{x}_t = (\y_{t-1}^{\prime},\cdots,\y_{t-P}^{\prime})^{\prime}$, and the loss function is given below,
	\begin{equation}
		\label{eq:loss_function}
		\cm{L}_T(\cm{A}) = \ssumT\left\|\y_t - (f(\A_1\otimes \A_1), f(\A_2\otimes \A_2), \cdots, f(\A_P\otimes \A_P))\bm{x}_{t}\right\|_2^2.
	\end{equation}
As a result, the OLS estimator can be defined as
	\begin{equation*}
		\label{eq:rank_const_est}
		\widehat{\cm{A}}=\argmin\limits_{\cmt{A}\in\bm\Theta} \cm{L}_T(\cm{A}) \hspace{3mm}\text{with}\hspace{3mm} \widehat{\cm{A}}_{(1)}=(\widehat{\A}_1,\ldots,\widehat{\A}_P).
	\end{equation*}
The rank and slice-norm constraints make $\bm\Theta$ compact, so
continuity of $\cm{L}_T$ guarantees the existence of a global
minimizer. Since $\cm{A}^*\in\bm\Theta$, every such minimizer satisfies
$\cm{L}_T(\widehat{\cm{A}})\leq\cm{L}_T(\cm{A}^*)$.

By Remark~\ref{remark:sign-identification}, the fitted values and
the loss are invariant under lag-specific sign changes. We therefore
measure coefficient estimation error by the sign-aligned distance
\begin{align}
	\label{estimation_distance}
	d_{\pm}(\widehat{\cm{A}},\cm{A}^*)
	&= \min_{s\in\{-1,1\}^P}
	\|\widehat{\cm{A}}\times_3\bm{D}_s-\cm{A}^*\|_{\Fr},
\end{align}
where $s=(s_1,\ldots,s_P)^\prime$ is the vector of
lag-specific signs and $\bm{D}_s=\operatorname{diag}(s_1,\ldots,s_P)$.
\begin{remark}
	If $\Y_{T-j+1}$ is positive semidefinite for $1\leq j\leq P$, then
	the bilinear forecast
	$\widehat{\Y}_{T+1}=\sum_{j=1}^P
	\widehat{\A}_j\Y_{T-j+1}\widehat{\A}_j^{\prime}$
	is positive semidefinite. For forecasts based on centered data as in
	Section~\ref{section4.3}, the forecast obtained after adding back the
	sample mean can be projected onto the positive semidefinite cone
	when needed.
\end{remark}

\begin{assum}[Structured sub-exponential innovations]
	\label{assum:error}
	Let $\bm{\Lambda}_1,\ldots,\bm{\Lambda}_K\in\mathbb{R}^{N\times N}$
	be deterministic positive semidefinite matrices, with $1\leq K\leq q$.
	Define
	$\bm{R}=(\vech(\bm{\Lambda}_1),\ldots,\vech(\bm{\Lambda}_K))
	\in\mathbb{R}^{q\times K}$, with
	$\sigma_R=\|\bm{R}\|_{\op}$ and $\operatorname{rank}(\bm{R})=K$.
	The innovation is given by
	$\bm{E}_t=\sum_{k=1}^K(w_{kt}-1)\bm{\Lambda}_k$.
	The vectors $\bm{w}_t=(w_{1t},\ldots,w_{Kt})^{\prime}$ are i.i.d.\
	over time and have mutually independent components satisfying
	$w_{kt}\geq 0$ and $\E(w_{kt})=1$. For some constant $\gamma\geq 1$
	and all $k$ and $t$,
	\begin{align*}
		\E[\exp\{\lambda(w_{kt}-1)\}]
		&\leq \exp(\gamma^2\lambda^2/2),
		\qquad |\lambda|\leq 1/\gamma.
	\end{align*}
\end{assum}

Under Assumption~\ref{assum:error}, $\bm{E}_t$ is obtained by
centering a weighted sum of positive semidefinite matrices.
The weights may be unbounded, and the centered innovation has
mean zero and can have negative eigenvalues.
The assumption includes the quadratic construction with $K=N$,
$\bm{\Lambda}_k=\bm{c}_k\bm{c}_k^{\prime}$, and $w_{kt}=\xi_{kt}^2$,
where $\bm{c}_k$ is the $k$th column of $\bm{\Sigma}_e^{1/2}$
for a positive definite matrix $\bm{\Sigma}_e$.
The vectors $\bm{\xi}_t=(\xi_{1t},\ldots,\xi_{Nt})^{\prime}$ are i.i.d.\
over time and have independent standardized sub-Gaussian components
with uniformly bounded sub-Gaussian norms. In this case,
$\sigma_R\leq\lambda_{\max}(\bm{\Sigma}_e)$.

\begin{remark}[Innovation structure]
	\label{remark:error-scope}
	Under Assumption~\ref{assum:error}, the vectors
	$\bm{\zeta}_t=(w_{1t}-1,\ldots,w_{Kt}-1)^{\prime}$ are i.i.d.\
	over time. The half-vectorized innovation
	$\bm{e}_t=\vech(\bm{E}_t)=\bm{R}\bm{\zeta}_t$
	lies in the fixed $K$-dimensional subspace $\operatorname{col}(\bm{R})$.
	Since the components of $\bm{\zeta}_t$ are mutually independent,
	$\cov(\bm{e}_t)=\bm{R}\,\diag\{\var(w_{1t}),\ldots,\var(w_{Kt})\}
	\,\bm{R}^{\prime}$.
	This covariance matrix has rank at most $K$ and is positive definite
	if $K=q$ and $\var(w_{kt})>0$ for every $k$.
	Remark~\ref{remark:gamma-singular} discusses the implications for the
	predictor covariance and the restricted design conditions.
	In Section~\ref{section4}, Assumption~\ref{assum:error} applies to the
	innovations of the centered latent process, with additional error
	arising from the estimation of the volatility matrices.
\end{remark}

Following \citet{basu2015regularized}, we define two measures of
dependence based on the autoregressive polynomial,
\begin{equation*}
	\mu_{\min}(\cm{A})
	:= \min_{|z|=1}\lambda_{\min}
	\bigl(\widebar{\cm{A}}(z)\cm{A}(z)\bigr),\quad
	\mu_{\max}(\cm{A})
	:= \max_{|z|=1}\lambda_{\max}
	\bigl(\widebar{\cm{A}}(z)\cm{A}(z)\bigr),
\end{equation*}
where $\widebar{\cm{A}}(z)$ denotes the conjugate transpose of
$\cm{A}(z)$. The VAR($P$) model in \eqref{eq:bilinear_arp_vech}
has a $qP$-dimensional VAR(1) companion form with matrix polynomial
$\bm{C}(z)$. We define $\mu_{\min}(\bm{C})$ and
$\mu_{\max}(\bm{C})$ analogously. The two representations can yield
different values of these measures.

Let $\bm{\Gamma}_x=\E(\bm{x}_t\bm{x}_t^{\prime})$,
$\kappa_U=\lambda_{\max}(\bm{\Gamma}_x)$,
$c_U=\sigma_R^2/\mu_{\min}(\bm{C}^*)$, and
$\underline{\delta}_A=\min_{1\leq j\leq P}\|\A_j^*\|_{\Fr}$,
where $\bm{C}^*(z)$ denotes the companion polynomial associated
with the true coefficient tensor $\cm{A}^*$.
We use $d_{\mathcal M}=r_1r_2r_3+Nr_1+Nr_2+Pr_3$ as a measure of
the complexity of the Tucker parameterization in \eqref{tensor-2}.

We first establish a conditional local coefficient error bound
under the following restricted design condition.

For a coefficient perturbation $\D=\cm{A}-\cm{A}^*$ with frontal
slices $\D_j=\A_j-\A_j^*$, define
\begin{align*}
	H(\D)
	&=\bigl(
	\A_1^*\otimes\D_1+\D_1\otimes\A_1^*,\ldots,
	\A_P^*\otimes\D_P+\D_P\otimes\A_P^*
	\bigr).
\end{align*}
Applying $f$ to each lag block gives the linear term
$f(H(\D))$ in the expansion of
$\bm{B}(\cm{A}^*+\D)-\bm{B}(\cm{A}^*)$.

For the local bounds, assume that there exists a constant
$0<\kappa_L\leq\kappa_U$ such that
\begin{equation}
	\label{eq:restricted-design}
	\E\|f(H(\D))\bm{x}_t\|_2^2
	\geq \kappa_L\|f(H(\D))\|_{\Fr}^2
\end{equation}
for every perturbation $\D$ with $\rank(\D_{(i)})\leq 2r_i$,
$i=1,2,3$, where $\D_{(i)}$ denotes the mode-$i$ unfolding of $\D$.
The constant $\kappa_L$ measures predictor variation along these
linearized directions and is defined explicitly in the supplementary
material. This condition can hold when the predictor covariance
matrix is singular. The global bound in Theorem~\ref{prop:global}
uses a restricted design condition on the exact differences between
transition matrices.

\begin{thm}[Conditional local coefficient bound]
	\label{prop:local-conditional}
	Suppose that Assumptions~\ref{assum:stationary} and
	\ref{assum:error} hold, $\underline{\delta}_A>0$, and the restricted
	design condition \eqref{eq:restricted-design} is satisfied.
	Define $\rho=(16\sqrt{2})^{-1}\underline{\delta}_A
	\kappa_L^{1/2}\kappa_U^{-1/2}$,
	$\kappa_H=(2\sqrt{2})^{-1}\underline{\delta}_A\kappa_L^{1/2}
	c_U^{-1/2}\bar\delta_A^{-1}$,
	$\kappa_K=\sqrt{\kappa_U/c_U}$, and
	$\kappa=\min\{\kappa_H,\kappa_K\}$.
	If $T\gtrsim\max\{d_{\mathcal M}\gamma^4\kappa^{-4},
	d_{\mathcal M}^2\gamma^2\kappa^{-2},
	\gamma^2c_U\kappa_U^{-1}d_{\mathcal M}^3\}$, then, with probability
	at least $1-\exp(-Cd_{\mathcal M})$, the bound
	\begin{align*}
		d_\pm(\widehat{\cm A},\cm A^*)
		&\leq
		\frac{C\sigma_R\gamma\sqrt{\kappa_U}\bar\delta_A}
		{\kappa_L\underline{\delta}_A^2}
		\sqrt{\frac{d_{\mathcal M}}{T}}
	\end{align*}
	holds simultaneously for all tensors $\widehat{\cm A}$ with mode-$i$
	ranks at most $r_i$ for $i=1,2,3$, satisfying
	$\cm L_T(\widehat{\cm A})\leq\cm L_T(\cm A^*)$ and
	$d_\pm(\widehat{\cm A},\cm A^*)\leq\rho$.
	Here, $C>0$ denotes a generic absolute constant that may vary from
	one occurrence to another.
\end{thm}

For fixed $N$, $P$, Tucker ranks, and model constants, the bound in
Theorem~\ref{prop:local-conditional} is of order $T^{-1/2}$.
The condition $\underline{\delta}_A>0$ requires each true lag
coefficient matrix to be nonzero. The local curvature term
$\kappa_L\underline{\delta}_A^2$ arises by combining the restricted
design condition \eqref{eq:restricted-design} with the linearized
separation bound
$\|f(H(\D))\|_{\Fr}\geq 2^{-1/2}\underline{\delta}_A\|\D\|_{\Fr}$
in Lemma~C.2(ii) of the supplementary material.

We next establish a global coefficient error bound using a restricted
design condition on exact differences between transition matrices.

\begin{assum}[Global restricted design condition]
	\label{assum:global-design}
	For $\cm{A}\in\bm{\Theta}$, let
	$\bm{F}_{\cmt A}=\bm{B}(\cm{A})-\bm{B}^*$, where $\bm{B}(\cdot)$
	is defined in \eqref{eq:theorem1-transition}.
	There exists a constant $\kappa_G>0$ such that
	\begin{equation}
		\label{eq:global-design}
		\E\|\bm{F}_{\cmt A}\bm{x}_t\|_2^2
		\geq \kappa_G\|\bm{F}_{\cmt A}\|_{\Fr}^2
		\qquad \text{for every } \cm{A}\in\bm{\Theta}.
	\end{equation}
\end{assum}

\begin{remark}
	\label{remark:gamma-singular}
	Condition \eqref{eq:global-design} yields identification up to
	lag-specific signs. If $\bm{B}(\cm{A})\bm{x}_t=\bm{B}^*\bm{x}_t$
	almost surely for some $\cm{A}\in\bm{\Theta}$, then
	$\bm{F}_{\cmt A}=\bm{0}$ by \eqref{eq:global-design}, and
	Lemma~C.1(i) implies
	$\A_j=\pm\A_j^*$ for each $j$.
	Since $\E\|\bm{F}_{\cmt A}\bm{x}_t\|_2^2
	\leq\kappa_U\|\bm{F}_{\cmt A}\|_{\Fr}^2$, we have
	$\kappa_G\leq\kappa_U$ whenever $\bm{F}_{\cmt A}\neq\bm{0}$
	for some $\cm{A}\in\bm{\Theta}$.
	
	Under Assumption~\ref{assum:error}, $\bm{e}_t$ lies in the
	$K$-dimensional subspace $\operatorname{col}(\bm{R})$.
	By \eqref{eq:factor}, $\bm{B}^*\bm{x}_t=\vech(\U\bm{F}_t\U^{\prime})$
	lies in the subspace
	$\{\vech(\U\bm{X}\U^{\prime}):\bm{X}\in\mathbb{R}^{r_1\times r_1},
	\ \bm{X}=\bm{X}^{\prime}\}$, which has dimension $r_1(r_1+1)/2$.
	Hence $\y_t$ lies in the sum of these two subspaces and
	$\rank(\bm{\Gamma}_x)\leq P\min\{q,K+r_1(r_1+1)/2\}$.
	In particular, $\bm{\Gamma}_x$ is singular whenever
	$K+r_1(r_1+1)/2<q$, including the case $K=N$ with $N\geq r_1+2$.
	Both restricted design conditions can hold when $\bm{\Gamma}_x$ is
	singular. Supplementary Example~C.1
	gives a construction with $N\geq3$, $K=N$, and
	$\rank(\bm{\Gamma}_x)=N+1<q$ that satisfies
	\eqref{eq:restricted-design} and \eqref{eq:global-design}.
\end{remark}

\begin{thm}[Global coefficient error bound]
	\label{prop:global}
	Suppose that Assumptions~\ref{assum:stationary}, \ref{assum:error},
	and \ref{assum:global-design} hold and $\underline{\delta}_A>0$.
	Let
	$L_G=\log\{C_0\sqrt{\kappa_U}(1+\bar\delta_A\sqrt{P})
	\kappa_G^{-1/2}\underline{\delta}_A^{-1}\}$,
	where $C_0$ is a fixed absolute constant chosen sufficiently large
	that $L_G\geq 1$. Assume that $T\gtrsim\max\{
	L_Gd_{\mathcal M}\gamma^4c_U^2\kappa_G^{-2},
	L_G^2d_{\mathcal M}^2\gamma^2c_U\kappa_G^{-1},
	c_U\gamma^2d_{\mathcal M}^3\kappa_U^{-1},
	\gamma^2\sigma_R^2\kappa_Ud_{\mathcal M}
	\kappa_G^{-2}\underline{\delta}_A^{-4}\}$.
	Then, with probability at least $1-\exp(-Cd_{\mathcal M})$,
	every constrained OLS estimator $\widehat{\cm A}\in\bm{\Theta}$
	satisfies
	\begin{align*}
		d_\pm(\widehat{\cm A},\cm A^*)
		&\leq
		\frac{C\sigma_R\gamma\sqrt{\kappa_U}\bar\delta_A}
		{\kappa_G\underline{\delta}_A^2}
		\sqrt{\frac{d_{\mathcal M}}{T}},
	\end{align*}
	where $C>0$ denotes a generic absolute constant that may vary
	from one occurrence to another.
\end{thm}

The bound in Theorem~\ref{prop:global} contains the same
$\sqrt{d_{\mathcal M}/T}$ factor as the local bound in
Theorem~\ref{prop:local-conditional}. The global and local curvature
factors are $\kappa_G\underline{\delta}_A^2$ and
$\kappa_L\underline{\delta}_A^2$, respectively.
The constant $\kappa_G$ measures predictor variation along exact
differences between the transition operators for candidates in
$\bm{\Theta}$ and the true transition operator. The constant
$\kappa_L$ measures predictor variation along linearized low-rank
directions.
Supplementary Example~C.1 illustrates how
these constants can differ. In the example, $P=1$ and, for each
fixed $N\geq 2$, the largest admissible $\kappa_G$ tends to zero
as $\alpha=\|\A_1^*\|_{\Fr}$ tends to zero, and $\kappa_L$ can be
chosen to be a positive constant independent of $\alpha$.

Under the conditions of Theorems~\ref{prop:local-conditional} and
\ref{prop:global}, every constrained OLS estimator also satisfies
the local bound once the global error bound is at most $\rho$.
See Corollary~1 in the supplementary material
for the additional sample-size condition.

\subsection{Gradient descent algorithm}
	\label{section 3.2}

This subsection presents a gradient descent algorithm for computing a candidate solution of the factorized least-squares problem.
Specifically, for any tensor $\cm {A} \in \bm{\Theta}$, there exists a Tucker decomposition represented as  $\cm{A}=\cm{G} \times_{1} {\boldsymbol{U}} \times_{2} \boldsymbol{V} \times_{3} \boldsymbol{L}$ with $\cm{G} \in \mathbb{R}^{r_1 \times r_2 \times r_3}, \boldsymbol{U} \in \mathbb{R}^{N \times r_1}$, $\boldsymbol{V} \in \mathbb{R}^{N \times r_2}$ and $\bm{L} \in \mathbb{R}^{P \times r_3}$. The loss function in Section \ref{section3.1} can then be written as $\cm{L}_T\left(\cm{G}, \boldsymbol{U}, \boldsymbol{V}, \boldsymbol{L} \right):=\cm{L}_T\left(\cm{G} \times_{ 1} \boldsymbol{U} \times_2 \boldsymbol{V} \times_3 \boldsymbol{L} \right)$. We regularize this objective by adding three penalties:
	\begin{align*}
		\cm{L}_T^{\mathrm{GD}}\left(\cm{G}, \boldsymbol{U}, \boldsymbol{V}, \boldsymbol{L} \right)=&\cm{L}_T\left(\cm{G}, \boldsymbol{U}, \boldsymbol{V}, \boldsymbol{L} \right)\\
		&+\frac{a}{2}\left(\left\|\boldsymbol{U}^{\prime} \boldsymbol{U}-b^2 \boldsymbol{I}_{r_1}\right\|_{\mathrm{F}}^2+\left\|\boldsymbol{V}^{\prime} \boldsymbol{V}-b^2 \boldsymbol{I}_{r_2}\right\|_{\mathrm{F}}^2+\left\|\boldsymbol{L}^{\prime} \boldsymbol{L}-b^2 \boldsymbol{I}_{r_3}\right\|_{\mathrm{F}}^2\right),
	\end{align*}
	where $a,b>0$ are tuning parameters. The penalties encourage each factor matrix to have orthogonal
	columns of norm $b$ \citep{han2022}. Every tensor in $\bm{\Theta}$
	admits a Tucker representation with all three penalties equal to
	zero. Thus, any global minimizer of the penalized objective over
	factor tuples whose reconstructed tensor belongs to $\bm{\Theta}$
	yields a constrained OLS estimator.

After initialization and each gradient update, we multiply the
current core tensor by $s(\widehat{\cm{A}})$, where
$\widehat{\cm{A}}$ is the tensor reconstructed before rescaling and
\begin{align}
	\label{rescale}
	s(\widehat{\cm{A}})
	&= \frac{\bar\delta_A}
	{\max\{\bar\delta_A,\max_{1\leq j\leq P}
		\|\widehat{\A}_j\|_{\Fr}\}}.
\end{align}
The reconstructed tensor after rescaling belongs to $\bm{\Theta}$.
Algorithm~1 in the supplementary material gives
the initialization, gradient updates, and stopping rule.

When the Tucker ranks are unknown, they can be selected using the
Bayesian information criterion
\begin{equation}
	\label{eq:BIC}
	\mathrm{BIC}(\bm{r})
	=\frac{1}{2}\log\{\cm{L}_T(\widehat{\cm{A}}(\bm{r}))\}
	+\frac{d_{\mathcal M}(\bm{r})\log T}{2T},
\end{equation}
where $\widehat{\cm{A}}(\bm{r})$ is the algorithm output for rank
bounds $\bm{r}=(r_1,r_2,r_3)$ and
$d_{\mathcal M}(\bm{r})=r_1r_2r_3+Nr_1+Nr_2+Pr_3$ counts the
entries in the Tucker core and factor matrices.

\section{Application to large volatility matrices}
\label{section4}

\subsection{Modeling daily integrated volatility matrices}
\label{section4.1}

We apply the LR-SMAR model in \eqref{eq:bilinear_arp} and
\eqref{tensor-2} to daily integrated volatility matrices, which
are latent and must be estimated from high-frequency observations.
Throughout this section, $t$ denotes continuous time and $n$
indexes trading days.

Let $\bm{X}(t)=(X_1(t),\ldots,X_N(t))^{\prime}$ denote the vector
of underlying log prices of $N$ assets. We assume that $\bm{X}(t)$
follows the factor diffusion
\begin{equation}
	\label{log_price}
	\mathrm{d}\bm{X}(t)
	=\bm{\mu}(t)\,\mathrm{d}t
	+\bm{\vartheta}^{\prime}(t)\,\mathrm{d}\bm{W}^*(t)
	+\bm{\sigma}^{\prime}(t)\,\mathrm{d}\bm{W}(t),
\end{equation}
where $\bm{\mu}(t)\in\mathbb{R}^{N}$ is the drift vector,
$\bm{\vartheta}(t)\in\mathbb{R}^{r\times N}$ is the factor loading
matrix, and $\bm{\sigma}(t)\in\mathbb{R}^{N\times N}$.
The processes $\bm{W}^*(t)$ and $\bm{W}(t)$ are independent
standard Brownian motions of dimensions $r$ and $N$, respectively.
All processes are defined on a common filtered probability space
$(\Omega,\mathcal{F},\{\mathcal{F}_t\}_{t\geq 0},\mathbb{P})$
satisfying the usual conditions.

The spot volatility matrix is
$\bm{\gamma}(t)=\bm{\vartheta}^{\prime}(t)\bm{\vartheta}(t)
+\bm{\sigma}^{\prime}(t)\bm{\sigma}(t)$, and
the corresponding integrated volatility matrix on $n$-th day is 
\begin{equation}
	\label{lowrankandsparse}
	\bm{\Gamma}_n =\int_{n-1}^{n}\bm {\gamma}(t) d t =\int_{n-1}^{n}\bm {\vartheta}^{\prime}(t) \bm{\vartheta}(t)d t + \int_{n-1}^{n} \bm {\sigma}^{\prime}(t) \bm \sigma(t)d t :=\bm{\Theta}_n +\bm{\Sigma}_n.
\end{equation}
The matrices $\bm{\Theta}_n$ and $\bm{\Sigma}_n$ represent the
integrated covariance contributions of the common and idiosyncratic
shocks, respectively \citep{KimFan,Shin2023}. The rank and sparsity
conditions used for POET estimation are given in Section~\ref{section4.2}.

Motivated by matrix-valued volatility models
\citep{gourieroux2009wishart,golosnoy2012conditional},
we model the daily dynamics of $\{\bm{\Gamma}_n\}$ as
\begin{align}
	\label{eq:add}
	\bm{\Gamma}_n
	&=\bm{A}_0+\sum_{\ell=1}^P
	\bm{A}_\ell\bm{\Gamma}_{n-\ell}\bm{A}_\ell^{\prime}
	+\bm{E}_n,
\end{align}
where $\bm{A}_0$ is a symmetric intercept matrix and $\bm{E}_n$
is a mean-zero symmetric innovation matrix. We impose the
low-Tucker-rank restriction \eqref{tensor-2} on the tensor formed by
$\bm{A}_1,\ldots,\bm{A}_P$.

To preserve positive semidefiniteness, we impose
Assumption~\ref{assum:error} and require
$\bm{A}_0-\sum_{k=1}^K\bm{\Lambda}_k\succeq\bm{0}$ and positive
semidefinite initial lag matrices
$\bm{\Gamma}_{1-P},\ldots,\bm{\Gamma}_0$. Under these conditions,
$\bm{A}_0+\bm{E}_n
=(\bm{A}_0-\sum_{k=1}^K\bm{\Lambda}_k)
+\sum_{k=1}^K w_{kn}\bm{\Lambda}_k\succeq\bm{0}$.
Each bilinear lag term preserves positive semidefiniteness, so
$\bm{\Gamma}_n\succeq\bm{0}$ for all $n\geq 1$ by induction.
For this application, we also assume $0\leq w_{kn}\leq M_w$ almost
surely for a fixed $M_w\geq 1$, which bounds the daily innovations.

\subsection{Large volatility matrix estimation}
\label{section4.2}

Consider the $i$th asset, and let
$n-1=t_{n,0}<t_{n,1}<\cdots<t_{n,m}=n$ denote the intraday
observation times on day $n$, where $m$ is the common number of
sampling intervals per day. We assume that the observed log prices
$\widetilde{X}_i(t)$ are contaminated by additive microstructure noise,
\begin{align}
    \label{noise}
    \widetilde{X}_i(t_{n,k})
    &=X_i(t_{n,k})+\epsilon_i(t_{n,k}),
    \qquad 1\leq n\leq T,\quad 0\leq k\leq m,
\end{align}
where $X_i(\cdot)$ is the true log-price process, the noise terms
$\{\epsilon_i(t_{n,k})\}$ have mean zero and finite variance, and
$\epsilon_i(\cdot)$ is independent of $X_i(\cdot)$.
Moreover, assets may trade at different times within a day,
which complicates estimation of the integrated volatility matrix.

Let $\widehat{\bm{\Gamma}}_n$ denote a symmetric initial estimator
of the daily integrated volatility matrix $\bm{\Gamma}_n$.
For the theoretical analysis, we assume that this estimator
satisfies the following entrywise concentration bound for
sufficiently small $x>0$,
\begin{align}
    \label{sub-gaussian conditions}
    \mathbb{P}\left\{
        \max_{1\leq n\leq T}
        \|\widehat{\bm{\Gamma}}_n-\bm{\Gamma}_n\|_{\max}
        \geq x
    \right\}
    &\leq C N^2 T\exp\{\log m-c\sqrt{m}\,x^2\},
\end{align}
where $\|\cdot\|_{\max}$ denotes the maximum absolute entry
and $C,c>0$ are constants independent of $N$, $T$, and $m$.
The multi-scale realized volatility matrix (MSRVM) estimator
satisfies \eqref{sub-gaussian conditions} on the common equally
spaced grid $t_{n,k}=n-1+k/m$ under the process and noise conditions
used in the proof of Theorem~1 of \citet{Taowangzhou2013}.

For the decomposition in \eqref{lowrankandsparse}, we assume
that $\rank(\bm{\Theta}_n)\leq r$ and that $\bm{\Sigma}_n$
satisfies the row-wise weighted sparsity condition D.1.
To apply principal orthogonal complement thresholding (POET)
\citep{KimFan2018}, we retain the leading $r$ eigencomponents
of $\widehat{\bm{\Gamma}}_n$ to obtain $\widehat{\bm{\Theta}}_n$
and apply the thresholding procedure in supplementary
Section~B to the residual
$\widehat{\bm{\Gamma}}_n-\widehat{\bm{\Theta}}_n$.
The resulting residual estimate $\widehat{\bm{\Sigma}}_n$
gives $\widehat{\bm{\Gamma}}_n^{\mathrm{POET}}
=\widehat{\bm{\Theta}}_n+\widehat{\bm{\Sigma}}_n$.

Under Assumption~D.1, with $v_m=C_vx$
for a fixed $C_v>0$ and $x+M_\sigma s_N/N$ sufficiently small,
the reconstruction bound (D.5)
in supplementary Section~B gives
\begin{align*}
    \max_{1\leq n\leq T}
    \|\widehat{\bm{\Gamma}}_n^{\mathrm{POET}}
      -\bm{\Gamma}_n\|_{\max}
    &\leq Cx
\end{align*}
on the event that
$\max_{1\leq n\leq T}
\|\widehat{\bm{\Gamma}}_n-\bm{\Gamma}_n\|_{\max}\leq x$.
Section~\ref{section4.3} requires the corresponding bounds
on the presample days and uses the sample-centered POET
estimates for LR-SMAR estimation.

For the empirical analysis in Section~\ref{section6}, we construct
pre-averaging realized volatility matrices (PRVMs) from intraday data
\citep[see][]{Christensen:2010}. We apply POET to the positive semidefinite
versions of these matrices and project the resulting POET estimates onto
the positive semidefinite cone.

\subsection{High-dimensional estimation}
\label{section4.3}

The LR-SMAR model in \eqref{eq:bilinear_arp} and \eqref{tensor-2}
is estimated using the sample-centered versions of the POET
matrices constructed in Section~\ref{section4.2}.
Under Assumption~\ref{assum:stationary}, let $\{\bm{\Gamma}_n\}$
be the stationary solution of \eqref{eq:add} initialized from
the infinite past. Let $\Y_n=\bm{\Gamma}_n-\mathbb{E}(\bm{\Gamma}_n)$
and $\widetilde{\bm Y}_n=\widehat{\bm{\Gamma}}_n^{\rm POET}
-T^{-1}\sum_{s=1}^{T}\widehat{\bm{\Gamma}}_s^{\rm POET}$, and denote
the resulting error by $\bm{\varUpsilon}_n=\widetilde{\bm Y}_n-\Y_n$.
Let $\bm\Psi_n=\widehat{\bm\Gamma}_n^{\rm POET}-\bm\Gamma_n$,
$\bar{\bm\Psi}=T^{-1}\sum_{s=1}^T\bm\Psi_s$, and
$\bar{\Y}=T^{-1}\sum_{s=1}^T\Y_s$. Then
$\bm\varUpsilon_n=\bm\Psi_n-\bar{\bm\Psi}-\bar{\Y}$.
Thus, $\bm\varUpsilon_n$ combines the high-frequency estimation
error with the sample-centering error.
Subtracting the mean equation from \eqref{eq:add} gives
$\Y_n=\sum_{j=1}^{P}\A_j\Y_{n-j}\A_j^{\prime}+\bm{E}_n$.
It follows that
\begin{equation}
    \label{MHAR_1}
    \widetilde{\Y}_n=\sum_{j=1}^{P}\A_j\widetilde{\Y}_{n-j}\A_j^{\prime}
    +\bm{\mathcal{E}}_n
    \quad\text{with}\quad
    \bm{\mathcal{E}}_n
    =\underbrace{\bm{\varUpsilon}_n-\sum_{j=1}^{P}
        \A_j\bm{\varUpsilon}_{n-j}\A_j^{\prime}}_{\text{estimation error}}
    +\underbrace{\bm{E}_n}_{\text{model error}}.
\end{equation}

\begin{assum}[Conditional concentration]
\label{assum:estimation}
Let $\zeta_{kn}=w_{kn}-1$ and
$\mathcal G_\Psi=\sigma(\bm{\Psi}_s:1-P\leq s\leq T)$.
There exists a constant $C_B>0$, independent of $N$, $T$, and $m$,
such that, for every finitely supported $\mathcal G_\Psi$-measurable
coefficient vector $\bm a=(a_{kn})_{1\leq k\leq K,\,n\leq T}$
and every $u>0$,
\begin{align*}
    \mathbb P\left(
        \left|\sum_{n\leq T}\sum_{k=1}^K a_{kn}\zeta_{kn}\right|
        > C_B\gamma\left\{\|\bm a\|_2\sqrt{u}
                         +\|\bm a\|_\infty u\right\}
        \,\middle|\,\mathcal G_\Psi
    \right)
    &\leq 2e^{-u}
    \qquad\text{almost surely}.
\end{align*}
The index set includes innovation times before the sample,
and $\|\bm a\|_2$ and $\|\bm a\|_\infty$ denote the Euclidean
norm and the maximum absolute coordinate, respectively.
\end{assum}

Assumption~\ref{assum:estimation} controls weighted sums of
innovations when the coefficients $a_{kn}$ may depend on the full
sequence of volatility-estimation errors. Under Assumption~\ref{assum:error},
a sufficient condition is that $\mathcal G_\Psi$ is independent
of $\sigma(\zeta_{kn}:1\leq k\leq K,\,n\leq T)$. Independence
between each innovation and its same-day estimation error is
insufficient because the coefficients $a_{kn}$ can also depend on
errors from other days. The entrywise bound \eqref{sub-gaussian conditions}
controls the magnitude of the initial estimation errors.
Verifying conditional concentration also requires accounting
for the dependence between daily innovations and volatility-estimation
errors, since both can depend on the same intraday price paths.
Establishing this conditional bound for the PRVM-based POET estimates
under an explicit model for intraday prices and microstructure
noise is left for future work.

Let $\cm L_{T,\hf}$ denote the least-squares loss in
\eqref{eq:loss_function} computed from the sample-centered
POET matrices $\{\widetilde{\Y}_n\}$. A constrained OLS
estimator satisfies
\begin{align*}
	\widehat{\cm A}_{\hf}
	&=\argmin_{\cmt A\in\bm{\Theta}}\cm L_{T,\hf}(\cm A).
\end{align*}
Since $\cm A^*\in\bm{\Theta}$, every such estimator satisfies
$\cm L_{T,\hf}(\widehat{\cm A}_{\hf})
\leq\cm L_{T,\hf}(\cm A^*)$.
The following results give conditional local and global bounds
that account for volatility-estimation and sample-centering errors.

In the high-frequency results, the generic constants and the implicit
constants in the sample-size conditions are independent of $N$, $T$,
and $m$. They may depend on the conditional concentration constant
$C_B$, the fixed factor rank and regularity constants in
Assumption~D.1, the threshold multiplier $C_v$,
the tail-bound constants in \eqref{sub-gaussian conditions}, and the
choice of $C_0$ once it is fixed.

\begin{thm}[Conditional local high-frequency bound]
	\label{prop:hf-local-conditional}
	Suppose that Assumptions~\ref{assum:stationary}, \ref{assum:error},
	and \ref{assum:estimation} hold, $\underline{\delta}_A>0$,
	and the restricted design condition \eqref{eq:restricted-design}
	is satisfied. Assume that the conditions of Proposition~D.1
	hold uniformly for $1-P\leq n\leq T$.
	Let $\rho$ and $\kappa$ be as in
	Theorem~\ref{prop:local-conditional}. Choose
	$x=C_0\{d_{\mathcal M}+\log(N^2Tm)\}^{1/2}m^{-1/4}$
	for a sufficiently large fixed constant $C_0$, and set $v_m=C_vx$
	as in Proposition~D.1. Require $x+M_\sigma s_N/N$
	to be sufficiently small. The implicit constants in the
	sample-size conditions below are chosen after $C_0$ is fixed.
	Suppose that $T\gtrsim\max\Bigl\{
	d_{\mathcal M}\gamma^4\kappa^{-4},\,
	d_{\mathcal M}^2\gamma^2\kappa^{-2},\,
	\gamma^2c_U\kappa_U^{-1}d_{\mathcal M}^3,\,
	\gamma^{2/3}\bigl(1+\sqrt2\,P\bar\delta_A^2\bigr)^{2/3}
	c_U^{2/3}P^{2/3}\sigma_R^{-2/3}\kappa_U^{-1/3}d_{\mathcal M}
	\Bigr\}$,
	and that $m\gtrsim\{d_{\mathcal M}+\log(N^2Tm)\}^2
	\max\Bigl\{
	q^2P^2\bar\delta_A^4\kappa_L^{-2}\underline{\delta}_A^{-4},\,
	\bigl(1+\sqrt2\,P\bar\delta_A^2\bigr)^4
	q^2d_{\mathcal M}^2\bar\delta_A^{-4}
	\Bigr\}$.
	Then, with probability at least $1-2\exp(-Cd_{\mathcal M})$,
	the following bound holds simultaneously for every tensor $\cm{A}_{\hf}$
	satisfying $\rank((\cm{A}_{\hf})_{(i)})\leq r_i$ for $i=1,2,3$,
	$\cm L_{T,\hf}(\cm{A}_{\hf})\leq\cm L_{T,\hf}(\cm A^*)$, and
	$d_\pm(\cm{A}_{\hf},\cm A^*)\leq\rho$:
	\begin{align*}
		d_\pm(\cm{A}_{\hf},\cm A^*)
		&\leq \frac{C}{\kappa_L\underline{\delta}_A^2}
		\Biggl\{
		\left(\sigma_R\gamma\sqrt{\kappa_U}\bar\delta_A
		+\gamma\sqrt{c_U}\bar\delta_A^2\right)
		\sqrt{\frac{d_{\mathcal M}}{T}}\\
		&\qquad+
		\frac{\bigl(1+\sqrt2\,P\bar\delta_A^2\bigr)
			\bar\delta_A q\sqrt P\,
			\{d_{\mathcal M}+\log(N^2Tm)\}}{\sqrt m}
		\Biggr\}.
	\end{align*}
\end{thm}

Theorem~\ref{prop:hf-local-conditional} applies in particular to
every constrained OLS minimizer within $d_\pm$-distance $\rho$
of $\cm A^*$. The terms proportional to $\sqrt{d_{\mathcal M}/T}$
account for estimation with the latent process, mixed terms
involving volatility-estimation errors, and sample centering.
The term with the factor $m^{-1/2}$ arises from products of two
volatility-estimation errors, each controlled by the $Cx$
reconstruction bound (D.5)
in supplementary Section~B.

\begin{thm}[Global estimation with volatility-estimation error]
\label{thm:hf}\label{cor:hf-global}
Suppose that Assumptions~\ref{assum:stationary}, \ref{assum:error},
\ref{assum:global-design}, and \ref{assum:estimation} hold, with
$\underline{\delta}_A>0$. Assume that the sample-size conditions
of Theorem~\ref{prop:global} hold for the latent centered process
$\{\Y_n\}$ and that the conditions of Proposition~D.1
hold uniformly for $1-P\leq n\leq T$.
Choose $x=C_0\{d_{\mathcal M}+\log(N^2Tm)\}^{1/2}m^{-1/4}$
for a sufficiently large fixed constant $C_0$, and set $v_m=C_vx$
as in Proposition~D.1. Require $x+M_\sigma s_N/N$
to be sufficiently small. Suppose additionally that
$T\gtrsim\max\Bigl\{
\left(\gamma\bigl(1+\sqrt2\,P\bar\delta_A^2\bigr)c_UP
\sigma_R^{-1}\kappa_U^{-1/2}\right)^{2/3}d_{\mathcal M},\,
\gamma^2c_U\kappa_G^{-1}d_{\mathcal M}^2
\Bigr\}$
and $m\gtrsim\{d_{\mathcal M}+\log(N^2Tm)\}^2
\max\Bigl\{
q^2P^2\kappa_G^{-2},\,
\bigl(1+\sqrt2\,P\bar\delta_A^2\bigr)^4
q^2\bar\delta_A^{-4}d_{\mathcal M}^2
\Bigr\}$,
with sufficiently large implicit constants.
If the expression in braces below is sufficiently small relative
to $\kappa_G\underline{\delta}_A^2$, then with probability at least
$1-\exp(-Cd_{\mathcal M})$, every constrained OLS estimator
$\widehat{\cm{A}}_{\hf}\in\bm{\Theta}$ satisfies
\begin{align*}
    d_\pm(\widehat{\cm{A}}_{\hf},\cm A^*)
    &\leq \frac{C\bar\delta_A}{\kappa_G\underline{\delta}_A^2}
    \Biggl\{
        \left(\sigma_R\gamma\sqrt{\kappa_U}
        +\gamma\sqrt{c_U}\bar\delta_A\right)
        \sqrt{\frac{d_{\mathcal M}}{T}}\\
    &\qquad+
        \frac{\bigl(1+\sqrt2\,P\bar\delta_A^2\bigr)q\sqrt P\,
        \{d_{\mathcal M}+\log(N^2Tm)\}}{\sqrt m}
    \Biggr\}.
\end{align*}
\end{thm}

Theorem~\ref{thm:hf} gives a uniform bound over all constrained
OLS estimators in $\bm{\Theta}$. The global and conditional local
bounds have the same dependence on $T$ and $m$, with curvature
factors $\kappa_G\underline{\delta}_A^2$ and
$\kappa_L\underline{\delta}_A^2$, respectively. The smallness
condition allows the quadratic perturbation term to be absorbed
into the global curvature bound. The factor $q$ in the term with
$m^{-1/2}$ comes from converting two entrywise reconstruction
bounds to Euclidean norm bounds.

Suppose Theorems~\ref{prop:hf-local-conditional} and~\ref{thm:hf}
apply with the same $x$ and POET threshold $v_m$.
If the right-hand side of the bound in Theorem~\ref{thm:hf}
is at most $\rho$, then every constrained OLS estimator lies within
the local neighborhood on the intersection of the two theorem events.
The local bound in Theorem~\ref{prop:hf-local-conditional} therefore
holds simultaneously for all such estimators with probability at least
$1-3\exp(-Cd_{\mathcal M})$.

\section[Simulation studies]{Simulation studies}
\label{section5}

This section conducts two simulation experiments to evaluate finite-sample performance of the proposed LR-SMAR model. The first examines how the coefficient estimation error of LR-SMAR varies with sample size, dimension, and Tucker rank. The second compares its one-step-ahead forecast
accuracy with that of competing models.

In the first experiment, we generate the series from
\eqref{eq:bilinear_arp} with centered innovations
$\bm{E}_t=\bm{\Sigma}_e^{1/2}(\bm{\Xi}_t-\bm{I}_N)
\bm{\Sigma}_e^{1/2}$, where $\bm{\Sigma}_e=c\bm{I}_N$,
$c\in\{1,1.2,1.4\}$, and
$\bm{\Xi}_t=\diag\{\xi_{1t}^2,\ldots,\xi_{Nt}^2\}$.
The variables $\xi_{it}$ are independent standard normals.
We set $r_1=r_2=r_3=r$ and generate the true coefficient tensor as
$\cm{A}^*=\cm{G}\times_1\U\times_2\V\times_3\bm{L}$.
The entries of $\cm{G}\in\mathbb{R}^{r\times r\times r}$
are drawn independently from the standard normal distribution,
and the core is rescaled to have $\|\cm{G}\|_{\Fr}=0.9$.
The factor matrices $\U$, $\V$, and $\bm{L}$ are obtained by
taking the first $r$ columns of the $Q$ factors from the QR
decompositions of independent standard Gaussian matrices.
The orthonormal factors give
$\sum_{j=1}^{P}\|\A_j^*\|_{\mathrm{op}}^2
\leq\|\cm{A}^*\|_{\Fr}^2=\|\cm{G}\|_{\Fr}^2=0.81<1$,
which ensures stability of the recursion.

For these innovations, $\sigma_R=\lambda_{\max}(\bm{\Sigma}_e)=c$.
For each fixed $c$, Theorems~\ref{prop:local-conditional}
and~\ref{prop:global} motivate $d_{\mathcal M}/T$ as a reference
rate for the normalized squared coefficient error
$d_\pm^2(\widehat{\cm{A}},\cm{A}^*)/c^2$.
The bounds have this dependence under the respective assumptions
of the two theorems and uniform control of the remaining factors,
with $d_{\mathcal M}=r^3+r(2N+P)$ in this experiment.
We consider three settings. In (a), $(N,P,r)=(20,10,4)$
and $T\in\{1250,1430,1670,2000,2500\}$, so that the values
of $T^{-1}$ are approximately equally spaced between
$4\times10^{-4}$ and $8\times10^{-4}$. In (b),
$(P,r,T)=(10,4,2500)$ and $N\in\{8,11,14,17,20\}$.
In (c), $(N,P,T)=(20,10,2500)$ and $r\in\{2,3,4,5,6\}$.

\begin{figure}[H]
	\centering
	\includegraphics[width=1\textwidth]{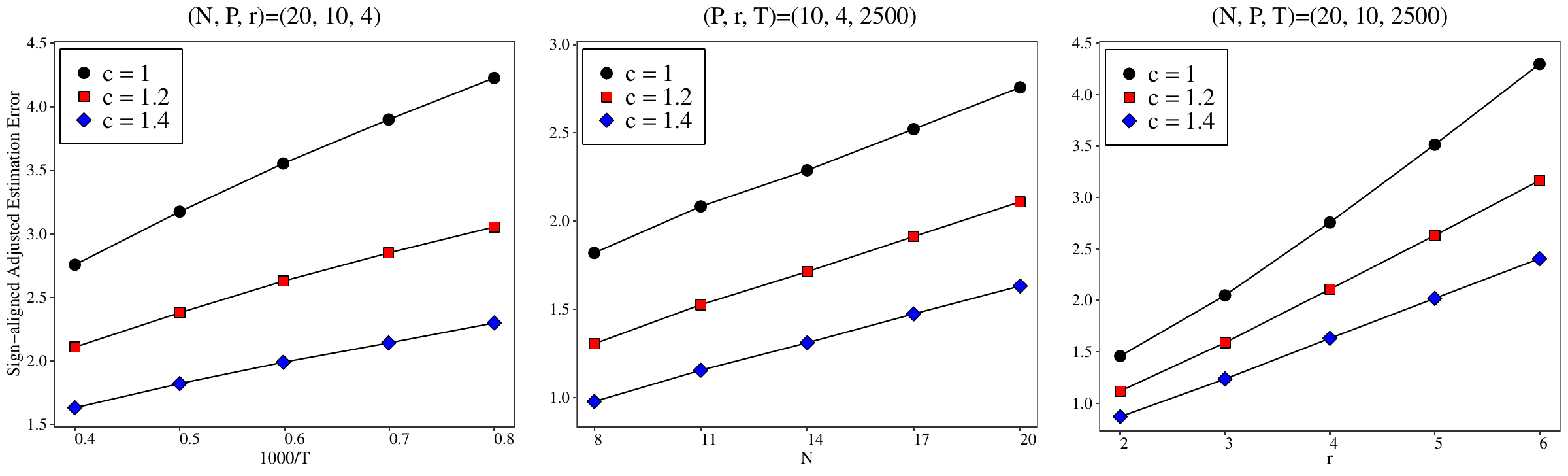}
	\caption{{Mean sign-aligned, noise-normalized squared coefficient error
$d_{\pm}^{2}(\widehat{\cm{A}},\cm{A}^{*})/c^2$
against $1000/T$, $N$, and $r$, respectively.}}
	\label{simulation_1}
\end{figure}

Algorithm 1 is employed to compute the coefficient estimate
$\widehat{\cm{A}}$ with a backtracking line search, an initial
trial step size of $\eta=1$, and a budget of 500 updates per run,
with the change at the final update assessed against the
tolerance $\zeta=10^{-8}$.
For each setting, we average the sign-aligned squared coefficient error
$d_{\pm}^{2}(\widehat{\cm{A}},\cm{A}^{*})/c^2$ over 500 replications.
Figure~\ref{simulation_1} plots
the resulting means against $1000/T$, $N$, and $r$ in panels
(a), (b), and (c), respectively. For each value of $c$, the
mean error increases approximately linearly with $T^{-1}$
over the range considered and increases with both $N$ and $r$.

The second experiment compares the one-step-ahead forecast
accuracy of LR-SMAR with that of VAR(22), vector HAR (VHAR)
\citep{Corsi:2009,HongLeeHwang:2020}, and multilinear low-rank
HAR (MLR-HAR) \citep{Yuanetal2024}. LR-SMAR is applied directly
to the symmetric matrices. The three competing models are
estimated from half-vectorized observations, and their
forecasts are reconstructed in matrix form.

The data-generating process is the same as in the first
experiment, with $(P,r,T,c)=(22,4,2500,1)$ and
$N\in\{8,14,20,30,50,100\}$. There are 500 replications
for each $N$. In each replication, the first $T$ observations
are used for estimation and observation $T+1$ is held out
for forecast evaluation. The training sample mean is
subtracted before estimation and added back to each forecast.
VAR(22) and VHAR are estimated by minimum-norm least squares.
Both LR-SMAR and MLR-HAR use Tucker ranks $(4,4,4)$, and
each LR-SMAR fit is allocated 500 gradient updates.

We measure forecast accuracy for each model
by the mean squared prediction error
$\mathrm{MSPE}=500^{-1}\sum_{k=1}^{500}
\|\bm{Y}_k^{\mathrm{pred}}-\bm{Y}_k\|_{\Fr}^2$,
where $\bm{Y}_k^{\mathrm{pred}}$ and $\bm{Y}_k$ are the
one-step-ahead forecast and target matrices in replication $k$,
respectively. Table~\ref{forecasting-simulation} reports the
one-step-ahead forecast MSPEs for the four models. LR-SMAR attains
the lowest MSPE at all six dimensions, with reductions of $0.55\%$
to $1.89\%$ relative to MLR-HAR.

\section{Real data analysis}
\label{section6}

\subsection{Prediction performance} 
\label{section6.1}

This section analyzes high-frequency trading data for $N=200$
constituents of the S\&P 500 Index over four sample periods,
2015--2019, 2017--2019, 2020--2024, and 2015--2024.
For each period, we reserve the last year for out-of-sample
forecast evaluation and use the preceding years as the initial
training sample. The two periods ending in 2019 allow us to
compare forecasts based on training samples of different lengths
for the same pre-pandemic evaluation year. The 2020--2024 period
includes the onset of the COVID-19 pandemic, and the 2015--2024
period extends the training history to include pre-pandemic
observations. Both periods use 2024 as the out-of-sample
evaluation year.

The trading data are obtained from Wharton Research Data Services
and cover the regular trading session from 9:30 a.m.\ to 4:00 p.m.
Following \citet{LPS:2015}, we use five-minute returns, with
$m=78$ return intervals from 79 price observations per full
trading day. We exclude overnight returns and estimate the
daily integrated volatility matrices using RCOV and POET.
For the POET threshold in supplementary Section~B, we set
$v_m=2(m+1)^{-1/4}\sqrt{\log N}$.
Following Section~\ref{section4.3}, we demean the RCOV and POET
matrix sequences within each rolling estimation window. The
sample mean is computed from observations in that window
and added back to the corresponding forecast.

This paper compares LR-SMAR with VAR(22), VHAR, and MLR-HAR.
LR-SMAR specifies the dynamics in matrix form, and the
three competing models specify dynamics for the half-vectorized
series in \eqref{eq:bilinear_arp_vech}. We fit VAR(22) by
minimum-norm least squares and estimate VHAR by ridge regression
with fixed 1-, 5-, and 22-day averaging windows. The number of
VHAR predictors exceeds the training sample size, and we select
the ridge multiplier by minimizing squared Frobenius forecast
loss in expanding-window validation within the initial training
sample. MLR-HAR and LR-SMAR allow for flexible, data-driven lag
structures through low-rank representations of the lag coefficients.
With $q=N(N+1)/2$, the autoregressive parameterizations of
VAR(22) and VHAR contain $22q^2$ and $3q^2$ coefficients,
respectively. The Tucker core and factor matrices contain
$r_1r_2r_3+Nr_1+Nr_2+Pr_3$ entries for LR-SMAR and
$r_1r_2r_3+qr_1+qr_2+Pr_3$ entries for MLR-HAR.

The autoregressive order is set to $P=22$ for both LR-SMAR and
MLR-HAR, matching the lag order of VAR(22) and the longest
averaging window of VHAR. For LR-SMAR and MLR-HAR, we set
$r_1=r_2=r$.
The Tucker ranks used for both models are reported
in supplementary Table~A.2 and held fixed
across forecast origins. For example, in the 200-stock 2015--2019
analysis, we select the LR-SMAR ranks for RCOV and POET by minimizing
the pooled one-step-ahead MSPE from expanding-window validation in
2016--2018.

We evaluate one-step-ahead forecasts using fixed-length rolling
windows. The initial training
windows contain $927$, $476$, $954$, and $2{,}120$ retained
trading days for the four sample periods, respectively. The
evaluation samples contain 239 trading days in 2019 and
216 in 2024. At each forecast origin, we re-estimate models
using the most recent $T$ retained trading days, where $T$ is the
length of the initial training window for the corresponding sample
period. The window then advances by one retained trading day.

Before evaluation, we floor the eigenvalues of each forecast at
a positive fraction of its largest eigenvalue, with the fraction
specific to the model and setting.
Table~\ref{forecasting-results-RCOV-POET} reports the mean squared
prediction errors (MSPEs) of the positive-definite forecasts for
200 stocks, and supplementary Table~A.1
reports the corresponding results for 50 and 100 stocks.
Within each sample period, all four models are evaluated against
the same target series for a given stock universe and realized measure.
Across these comparisons, LR-SMAR attains the lowest MSPE in all eight
settings for 200 stocks and in 15 of the 16 settings across the 50-
and 100-stock samples. MSPE increases with $N$ for each model, sample
period, and realized measure. Holding the evaluation year fixed, longer training
histories are associated with lower MSPEs in 42 of the 48
comparisons, including all comparisons for VHAR and LR-SMAR. POET-based forecasts generally have lower MSPEs than RCOV-based
ones, which may reflect the low-rank common structure captured by
POET.

\subsection{Outperformance against existing methods}
\label{section6.2}

Section~\ref{section6.1} reports the out-of-sample MSPEs of
LR-SMAR and three competing models, and this subsection further assesses forecast accuracy
using the Diebold--Mariano (DM) test \citep{Diebold:1995}
for pairwise comparisons and the Model Confidence Set (MCS)
procedure \citep{Hansen:2011} for a joint comparison. Finally, we apply the LR-SMAR model to explore its out-of-sample
portfolio allocation performance.

For each benchmark $b$, let $d_{b,t}$ denote the squared
Frobenius forecast loss of LR-SMAR on day $t$ minus that of
$b$. Both losses are computed against the same realized targets
as in Section~\ref{section6.1}. We apply a one-sided DM test of
$H_0\colon\E(d_{b,t})\geq 0$ against
$H_1\colon\E(d_{b,t})<0$. Supplementary
Table~A.3 reports the lower-tail $p$-values
from the DM tests. For the 200-stock sample, the tests
favor LR-SMAR at the nominal 5\% level in eight of eight comparisons
with VAR, six of eight with VHAR, and four of eight with MLR-HAR.
The four significant comparisons with MLR-HAR all use POET.

The MCS procedure sequentially tests equal predictive ability
among the remaining models and eliminates one model after each
rejection. Supplementary Table~A.4 reports
the model rankings and MCS $p$-values, denoted by $P_{\rm MCS}$.
For the 200-stock sample, LR-SMAR ranks first ($P_{\rm MCS}=1$)
and is retained in the 95\% model confidence set in all eight
settings.

We next evaluate the quality of predicted volatility matrices by applying them to portfolio allocation, an important task in finance.
Specifically, we plug in the predicted volatility matrices $\widetilde{\bm{\Gamma}}_n$  to the following minimum variance portfolio allocation problem:
\begin{equation*}
	\widehat{\bm \omega}_{n}=\argmin _{{\bm \omega}} {{\bm \omega}}^{\top} \widetilde{\bm{\Gamma}}_n {{\bm\omega}}, \quad \text { subject to } {{\bm\omega}}^{\top} \bm{1}=1 \text { and }\| {{\bm \omega}} \|_1 \leq c_0,
\end{equation*}
where $ \bm{1}=(1, \ldots, 1)^{\top} \in \mathbb{R}^{N}$, and $c_0$ is the gross exposure constraint ranging from 1 to 3.
The optimal portfolio $\widehat{\bm\omega}_n$ can be evaluated using
its annualized risk,
\begin{align*}
	R_n=\sqrt{252 \cdot {\widehat{\bm\omega}_n^{\top}} \widehat{\boldsymbol{\Gamma}}_n{\widehat{\bm\omega}_n}},
\end{align*}
where $\widehat{\boldsymbol{\Gamma}}_n$ is the estimated integrated volatility matrix on day $n$.
For each setting, we average
$R_n$ over the evaluation dates, comprising 239 retained
trading days in 2019 or 216 in 2024.

\begin{figure}[H]
	\centering
	\includegraphics[width=1\textwidth]{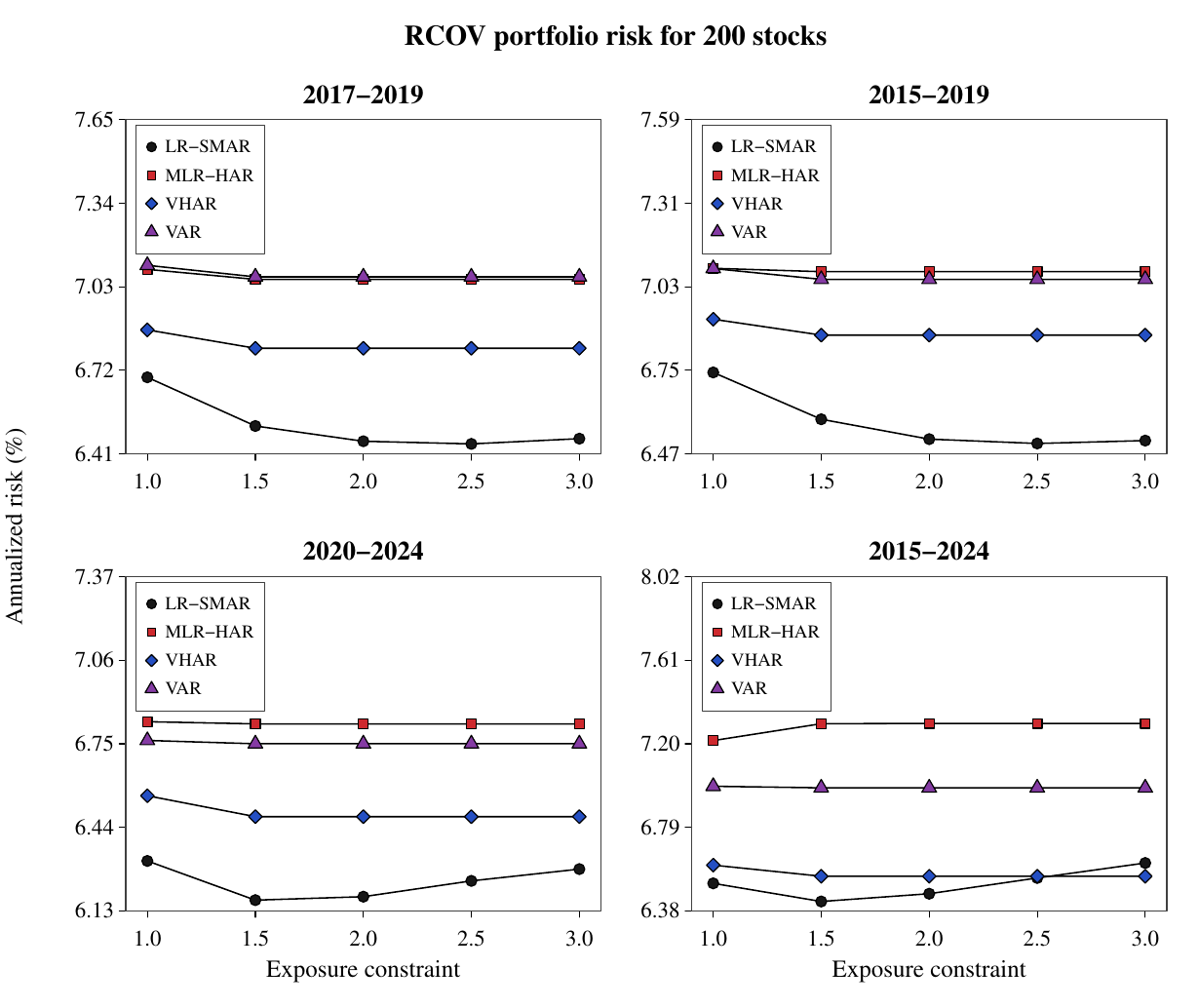}
	\caption{Out-of-sample risks of the optimal portfolios {for $N=200$ stocks based on RCOV.
	From left to right, the top row shows 2017--2019 and 2015--2019,
	and the bottom row shows 2020--2024 and 2015--2024.}}
	\label{risk_RCOV_200stocks}
\end{figure}

\begin{figure}[H]
	\centering
	\includegraphics[width=1\textwidth]{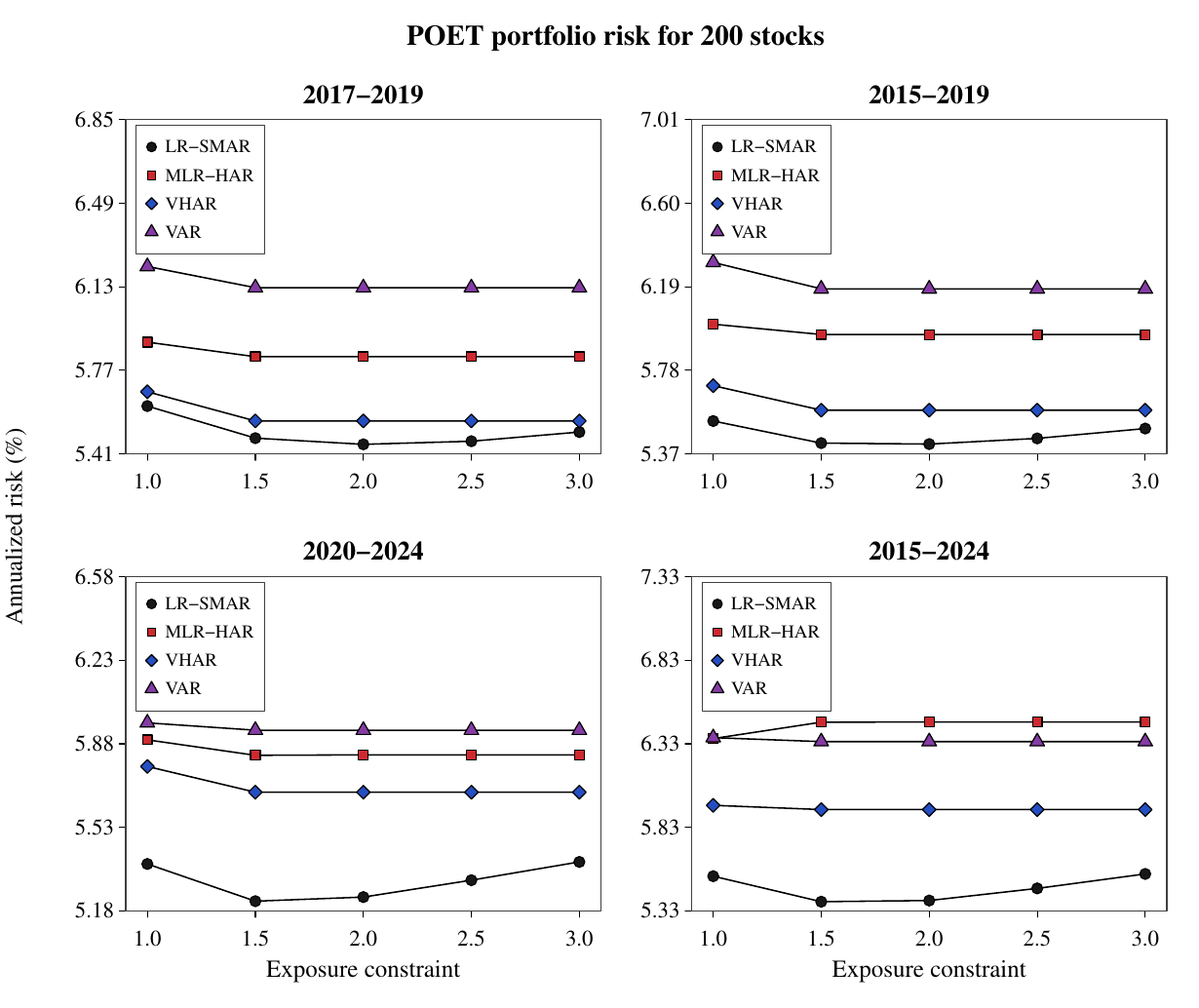}
	\caption{Out-of-sample risks of the optimal portfolios {for $N=200$ stocks based on POET.
	From left to right, the top row shows 2017--2019 and 2015--2019,
	and the bottom row shows 2020--2024 and 2015--2024.}}
	\label{risk_POET_200stocks}
\end{figure}

Figures~\ref{risk_RCOV_200stocks} and~\ref{risk_POET_200stocks}
report out-of-sample portfolio risks for the four models with
$N=200$ stocks, based on RCOV and POET, respectively.
The portfolio based on the LR-SMAR forecasts has
the lowest risk in 39 of the 40 comparisons. The single
exception is the 2015--2024 RCOV analysis at $c_0=3$,
where VHAR has the lowest risk. Supplementary
Figures~A.1--A.4
report the corresponding results for 50 and 100 stocks.

\section{Conclusion and discussion}
\label{section7}

This paper develops a low-rank bilinear autoregression for
symmetric matrix-valued time series. The bilinear lag terms
preserve symmetry, and the Tucker rank restriction gives the
lag coefficient matrices shared low-dimensional response and
predictor spaces. For structured sub-exponential innovations,
we establish non-asymptotic coefficient error bounds up to
lag-specific signs. The local bound applies to rank-constrained
candidates meeting the loss and neighborhood requirements, and the
global bound to every constrained least-squares minimizer over the
bounded parameter space. The two bounds rely on distinct restricted
design conditions, both of which can hold even when the predictor
covariance matrix is singular.

For daily integrated volatility matrices, the recursion preserves
positive semidefiniteness under the stated intercept and initialization
conditions. Under the high-frequency assumptions, including conditional
concentration, the coefficient error bounds account for volatility-estimation
and sample-centering errors.
In the application to 200 S\&P 500 constituents, LR-SMAR has a lower
MSPE than MLR-HAR in all eight comparisons.
For portfolio allocation, LR-SMAR
achieves the lowest out-of-sample risk with its eigenvalue-adjusted
forecasts in 39 of the 40 reported comparisons.

This paper can be extended along three possible directions.
First, the model could allow heavier-tailed innovations
\citep{Shin2021}, dependence among the latent innovation weights,
and conditional heteroskedasticity. For high-frequency data, it remains
to verify conditional concentration under explicit models for
intraday prices and microstructure noise. Second, future work could
develop data-driven diagnostics for the global restricted design
condition and study the convergence of gradient descent. Small-ball
methods \citep{Mendelson2015,Simchowitz2018} may help establish
conditional lower bounds. Finally, recurrent neural networks
\citep{Elman:1990,Hopfield:1982} and autoencoders
\citep{Gu:2021,Shen:2024} could provide nonlinear dimension reduction
that preserves matrix symmetry.

\bibliography{matrixito}

\renewcommand{\baselinestretch}{1.2}
\newpage
\begin{table}[H]
  \centering
  \caption{Mean squared one-step-ahead prediction errors based on 500 replications at $N=8,14,20,30, 50, 100$. The smallest errors are highlighted in boldface.}
  \label{forecasting-simulation}
  \begin{tabular}{crrrr}
    \toprule
   {$N$} & {VAR} & VHAR & MLR-HAR & LR-SMAR \\
    \midrule
     8 & {17.44} &{15.61} & {15.60} &  {\textbf{15.30}} \\
    14 & {36.88} &{30.81} & {30.31} & {\textbf{30.06}} \\
    20 & {56.58} & {44.24} & {42.92} & {\textbf{42.69}} \\
 {30} & {89.30} &{62.49} & {60.27} & {\textbf{59.69}} \\
  {50} & {204.64} & {108.70} & {100.13} &{\textbf{99.24}} \\
   {100} &{3205.19} & {237.02} & {199.76} & {\textbf{198.02}} \\
    \bottomrule
  \end{tabular}
\end{table}

\begin{table}[H]
  \centering
  \caption{MSPEs ($\times 10^{-5}$) for $N=200$ stocks by realized measure and sample period. The lowest MSPE in each row is shown in bold.}
  \label{forecasting-results-RCOV-POET}
  \begin{tabular}{lrrrr}
    \toprule
    Period & VAR & VHAR & MLR-HAR & LR-SMAR \\
    \midrule
    & \multicolumn{4}{c}{\textbf{RCOV}} \\
    \cmidrule(lr){2-5}
    2017--2019 & 22.37 & 23.38 & 15.94 & \textbf{15.23} \\
    2015--2019 & 24.62 & 22.68 & 15.66 & \textbf{13.47} \\
    2020--2024 & 25.33 & 19.81 & 18.00 & \textbf{17.66} \\
    2015--2024 & 21.71 & 17.84 & 17.60 & \textbf{17.53} \\
    \midrule
    & \multicolumn{4}{c}{\textbf{POET}} \\
    \cmidrule(lr){2-5}
    2017--2019 & 20.23 & 21.72 & 15.84 & \textbf{13.86} \\
    2015--2019 & 23.51 & 21.51 & 15.09 & \textbf{11.48} \\
    2020--2024 & 20.70 & 17.96 & 15.44 & \textbf{12.83} \\
    2015--2024 & 18.45 & 15.62 & 13.14 & \textbf{11.12} \\
    \bottomrule
  \end{tabular}
\end{table}

\end{document}